\documentclass[sigconf,screen]{acmart}

\usepackage{booktabs}
\usepackage{amsmath}
\usepackage{xcolor}
\usepackage{xspace}
\usepackage{enumitem}
\usepackage{tikz}
\usepackage{graphicx}
\DeclareMicrotypeSet{fencetext}{encoding={OT1,T1}}
\microtypesetup{expansion=fencetext}
\usepackage[capitalise,noabbrev]{cleveref}
\crefformat{section}{\textsection#2#1#3}\Crefformat{section}{\textsection#2#1#3}
\crefformat{subsection}{\textsection#2#1#3}\Crefformat{subsection}{\textsection#2#1#3}
\crefformat{subsubsection}{\textsection#2#1#3}\Crefformat{subsubsection}{\textsection#2#1#3}
\crefformat{appendix}{\textsection#2#1#3}\Crefformat{appendix}{\textsection#2#1#3}
\crefmultiformat{section}{\textsection#2#1#3}{ and~\textsection#2#1#3}{, \textsection#2#1#3}{, and~\textsection#2#1#3}
\crefmultiformat{subsection}{\textsection#2#1#3}{ and~\textsection#2#1#3}{, \textsection#2#1#3}{, and~\textsection#2#1#3}
\crefformat{equation}{Eq.~#2#1#3}\Crefformat{equation}{Eq.~#2#1#3}
\crefmultiformat{equation}{Eqs.~#2#1#3}{ and~#2#1#3}{, #2#1#3}{, and~#2#1#3}

\usetikzlibrary{positioning,arrows.meta}
\setlist{noitemsep, leftmargin=*, topsep=2pt}

\newcommand{\CFocc}{\ensuremath{\mathrm{CF}^{\mathrm{occ}}}\xspace}
\newcommand{\CFtra}{\ensuremath{\mathrm{CF}^{\mathrm{tra}}}\xspace}
\newcommand{\sysname}{\texttt{FENCE}\xspace}
\newcommand{\sysnamelong}{\textbf{F}ootprint of \textbf{EN}ergy and \textbf{C}ampus on \textbf{E}cosystems}
\newcommand{\LUIE}{\ensuremath{\mathrm{LUIE}}\xspace}

\DeclareRobustCommand{\circled}[1]{\tikz[baseline=(char.base)]{\small{\textbf{
			\node[shape=circle,fill,inner sep=0.75pt] (char) {\textcolor{white}{#1}};}}}}

\setcopyright{none}
\renewcommand\footnotetextcopyrightpermission[1]{}

\begin{document}

\title{Beyond the Fence Line: The Land Use Impact of AI Datacenters}

\author{Yi Ding}
\affiliation{%
  \institution{Purdue University}
  \city{West Lafayette}
  \state{Indiana}
  \country{USA}}
\email{yiding@purdue.edu}

\begin{abstract}
Assessments of AI datacenter land use typically focus on campus area inside the property fence, a frequent source of local opposition to new facilities. In practice, however, most of the land supporting a datacenter lies off site, in the power plants and fuel supply chains that serve it. Because electric grids size generation capacity for peak demand, increasing server density reduces campus area without lowering power-plant land requirements. Moreover, raw area alone does not capture ecological damage: a hectare's land use impact depends on local ecosystem sensitivity and when it was converted from its natural state. We present \sysname, a framework for quantifying both on-site and off-site land use impact of datacenters. \sysname allocates grid power-plant land to each datacenter by its contribution to peak demand, weighting each hectare by ecoregion sensitivity and facility age. Across 42 US AI datacenters (9.4~GW total), power plants and fuel supply chains occupy 5.4$\times$ more land than campuses and account for a larger share of land use impact at 32 of the 42 sites. Validation shows that \sysname's land use parameters predict the total area of new solar farms within 8\%, and that its findings hold under other inputs and impact factors. When siting the next 10~GW, \sysname reduces land use impact by 36\% without increasing carbon emissions or water consumption, while minimizing total land area increases by 29\%. Under peak-based allocation, each 10\% reduction in peak power draw lowers land use impact by 7\%, rewarding datacenters that deliver more compute with the same peak capacity.
\end{abstract}

\maketitle
\pagestyle{plain}

\section{Introduction}
\label{sec:intro}

\begin{figure}[t]
\centering
\includegraphics[width=\columnwidth]{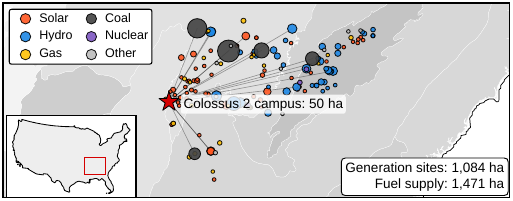}
\caption{Colossus~2, xAI's gigawatt-scale AI datacenter in Memphis, Tennessee~\cite{epoch2026colossus2}, has a campus of 50~ha inside its fence. However, the grid capacity serving it (TVA) occupies 1,084~ha across 144 power plants, and upstream fuel supply occupies another 1,471~ha. Circles are sized by capacity-allocated plant area; lines mark allocations above 15~ha.}
\vspace{-0.2in}
\label{fig:teaser}
\end{figure}

AI datacenters are rapidly becoming among the largest electricity users in the United States: datacenters accounted for 4.4\% of US electricity use in 2023, a share projected to reach 6.7--12\% by 2028~\cite{shehabi2024lbnl}. A single AI datacenter can now draw over a gigawatt, comparable to a large power plant~\cite{dck2026camellia}. Every datacenter also requires physical land, starting with its \emph{campus}, the site housing its server buildings, substations, and cooling infrastructure. In this paper, \emph{land use} refers to the total area occupied by a datacenter both on site and at the power plants, mines, and gas fields supplying its electricity. \emph{Land use impact} refers to the resulting ecological damage, quantified as expected species loss from occupying land and converting it from its natural state~\cite{scherer2023glam}. Unlike raw area, land use impact depends on both the location of the land and the timing of its conversion.

While sustainable computing research has measured datacenter carbon emissions~\cite{gupta2021chasing,gupta2022act,acun2023carbonexplorer} and water consumption~\cite{siddik2021footprint,li2023thirsty,wu2025scarf,jiang2025thirstyflops}, land use remains largely under-explored despite rapid capacity growth. US AI datacenters tracked by Epoch AI grew from 2.3~GW at the end of 2024 to 7.3~GW a year later, with announced projects reaching 43~GW by 2028~\cite{epoch2026dc}. A gigawatt-scale campus spans tens of hectares inside its property boundary, which we call its \emph{fence}. The power plants, solar farms, mines, and gas fields supplying it span thousands of hectares outside the fence (\cref{fig:teaser}). In some cases, utilities now build dedicated generation for a single facility: Louisiana regulators approved three gas plants totaling 2,262~MW for one Meta datacenter~\cite{spg2025entergy}.

Accounting for this land footprint is important for both local siting and global biodiversity. At the local level, land use has become a primary driver of community pushback: opposition blocked or delayed at least 75 US datacenter projects worth about \$130 billion in the first quarter of 2026~\cite{dcw2026q1}, and a Virginia court voided the rezoning of 2,100 acres for datacenters adjacent to a national battlefield park~\cite{vlw2026gateway}. At a broader scale, land use change is the leading driver of terrestrial biodiversity loss~\cite{ipbes2019}. Major sustainability reporting frameworks, including TNFD~\cite{tnfd2026status}, ISSB~\cite{issb2026nature}, EFRAG~\cite{efrag2026e4}, and SBTN~\cite{sbtn2024land}, now require companies to disclose land conversion across direct operations and supply chains.

Three lines of prior work address related aspects, yet none quantifies datacenter land use impact. First, biodiversity frameworks for computing, such as FABRIC~\cite{shi2025fabric} and BIRDS~\cite{shi2026birds}, model species loss from greenhouse gases, air and water pollutants, and water consumption, but omit land use despite its dominant role in biodiversity loss. Second, life cycle assessments (LCAs) of AI models and ICT services report land use only as a secondary indicator~\cite{schommer2026llm,falk2026morethancarbon,lopezlondono2024software}; they evaluate individual models, GPUs, or services rather than datacenters, exclude the campus itself, and do not quantify species loss. Third, studies that count datacenter land directly, via satellite imagery of campuses~\cite{janosov2026ndvi}, inventories of new projects and dedicated plants~\cite{bolanos2026aidc}, or average hectares per unit of electricity~\cite{unu2026ai,attennia2025shifting}, report raw area only, treating all hectares equally regardless of prior land cover or conversion age.

Existing area-based estimates are misleading for three reasons.
\circled{1} Campus area captures only a fraction of a datacenter's land; most lies off site, at serving power plants and, for coal and gas, at the mines, wells, and pipelines supplying fuel, which account for over 90\% of natural gas land use~\cite{lovering2022luie}. \circled{2} Power plants occupy land continuously regardless of utilization, and grids size generation capacity for annual \emph{peak} demand; a datacenter's share of power-plant land therefore depends on its contribution to grid peak rather than annual electricity use. \circled{3} Ecological impact varies sharply with location and age. Across the 15 ecoregions hosting US AI campuses, the impact of a developed hectare varies by up to 44$\times$~\cite{scherer2023glam}. Because ecosystems recover slowly, a new campus incurs fresh conversion impact today, whereas much grid generation land was converted decades ago for plants now past their design life.

This paper addresses three questions: how large is the off-site land use impact of AI datacenters? What determines whether impact falls on or off site? And which levers most effectively reduce it? Our \textbf{key insight} is that off-site land is governed by the generation capacity required for peak demand; increasing server density reduces campus area without shrinking off-site power-plant land.

\textbf{Approach.} We develop \sysname{} (\sysnamelong{}), a framework for quantifying datacenter land use impact grounded in five physical properties: land is occupied year after year; its impact is local; it recovers slowly; power systems are sized for peak demand; and much of the land behind power lies in fuel supply chains. \sysname{} operates in four steps:

\begin{itemize}
\item \emph{Scopes.} \sysname{} partitions datacenter land into four scopes: the campus (Scope~1), power plants (Scope~2), mines, wells, and pipelines supplying fuel (Scope~3a), and mines and factories producing hardware (Scope~3b). This extends the three scopes of carbon and water accounting~\cite{ghgprotocol,walker2026waterscopes}, splitting Scope~3 because fuel-supply land is tied to electricity and rivals power-plant land in scale, while hardware forms a separate supply chain.
\item \emph{Allocation.} On a shared grid, \sysname{} allocates power plant land by each datacenter's contribution to peak grid demand, matching utility cost-allocation rules~\cite{nrri1992costallocation}. When a datacenter has its dedicated generation, such as contracted solar farms or on-site gas turbines, \sysname{} accounts for those plants directly. Because allocation tracks peak power draw rather than annual energy, this rule rewards datacenters delivering more compute with the same peak capacity.
\item \emph{Impact.} \sysname{} converts area into land use impact using characterization factors from UNEP's Global Guidance for Life Cycle Impact Assessment (GLAM)~\cite{scherer2023glam}, which quantify ecoregion-specific occupation and transformation impacts. Following carbon accounting conventions for land use change, transformation impact is amortized over each facility's design life, so plants past their design life incur only occupation impact. Because prior land cover for most power plants is unknown, transformation is measured from the natural state; for solar farms on cropland, we also report conversion from cropland.
\item \emph{Levers.} \sysname{} expresses the off-site to on-site impact ratio as the product of three factors: campus density, grid power plant land per MW of peak capacity, and local ecosystem sensitivity and facility age. Power management adds a fourth lever: reducing demand during grid peak lowers allocated power plant land.
\end{itemize}

\textbf{Evaluation and findings.} We apply \sysname{} to 42 US AI datacenters that draw 9.4~GW in total~\cite{epoch2026dc}. We map each campus using a public datacenter footprint dataset~\cite{im3atlas} and satellite land-cover data~\cite{nlcd}, and use government records of every US power plant and of hourly load across 12 grids that serve the datacenters~\cite{eia923,eia860,eia930}. We estimate plant land from published averages for each source~\cite{lovering2022luie}, except for solar farms and gas plants, whose land we measure from 5,351 mapped solar arrays~\cite{uspvdb} and 60 new gas plants traced on land-cover maps. Our main findings are:
\begin{itemize}
\item \textbf{Model validation.} Out of sample, our solar land-use estimates predict the total area of newer solar farms within 8\%, whereas the literature median overstates it by nearly 2$\times$. Our central finding, that off-site impact exceeds on-site impact at most datacenters, holds across literature parameters, five alternative sets of impact factors, and 2,000 random parameter draws.
\item \textbf{Off-site land dominates.} Power plants occupy 2.3$\times$ as much land as campuses, and fuel supply brings the total to 5.4$\times$. Power plant area exceeds campus area at 35 of the 42 sites, but its land use impact exceeds campus impact at only 18 sites because every campus is newly built whereas much grid land is older. Including fuel supply, off-site impact exceeds on-site impact at 32 sites.
\item \textbf{Campus area does not predict total impact.} Campus area per MW, the metric typically scrutinized in zoning reviews, is uncorrelated with total land use impact per MW. How densely a campus is built explains 57\% of the variation in the ratio of power plant to campus impact.
\item \textbf{Siting is the strongest lever.} Siting the next 10~GW with \sysname{} reduces land use impact by 36\% without increasing carbon emissions or scarcity-weighted water consumption, whereas minimizing total land area increases impact by 29\%. Contracted solar reduces land use impact by 61\% when sited on former cropland, but doubles it on natural land. Each 10\% reduction in demand during grid peak lowers total land use impact by 7\%, a benefit that energy-based allocation would miss.
\end{itemize}

\textbf{Contributions.} We make three contributions: \textbf{(1)} \sysname{}, the first framework quantifying on-site and off-site datacenter land use impact by extending carbon accounting's scopes, grid allocation, and amortization rules to land (\cref{sec:framework}); \textbf{(2)} a validated study of 42 US AI datacenters quantifying on-site and off-site land use and impact, demonstrating why raw area misleads, with an open dataset of land intensities across 52 US grids and datacenter-level impacts (\cref{sec:results}); and \textbf{(3)} an evaluation of how campus design, power management, power procurement, and siting reduce land use impact (\cref{sec:results}).
\section{Background and Motivation}
\label{sec:background}

This section reviews how land use affects biodiversity and how its impact is quantified (\cref{sec:bg-lcia}), where electricity-related land resides (\cref{sec:bg-elec}), and what prior work shows about datacenter land (\cref{sec:bg-dc}). It concludes with a motivating example illustrating why campus area alone cannot rank datacenters by their land use impact (\cref{sec:bg-motiv}).

\subsection{Measuring Land Use Impact}
\label{sec:bg-lcia}

Land use change is the leading driver of terrestrial biodiversity loss~\cite{ipbes2019}. Life cycle impact assessment (LCIA), which translates resource use into environmental impacts, divides land use impact into two components~\cite{scherer2023glam}. \emph{Occupation} captures the ongoing impact of keeping land in human use, because land in use cannot return to its natural state. \emph{Transformation} captures the impact of initially converting land from its natural state to a new use, which persists over the decades required for ecological recovery.

\begin{figure}[t]
\centering
\includegraphics[width=\columnwidth]{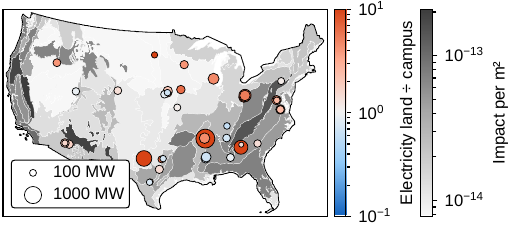}
\caption{The 42 US AI datacenters we study, on a map of land use impact per square meter of built-up land in each ecoregion (gray scale, PDF$\cdot$yr/m$^2$/yr)~\cite{scherer2023glam}. Circle size shows the power each datacenter draws today (MW), as reported by Epoch AI~\cite{epoch2026dc}. Color shows the land use impact magnitude of electricity land (Scopes~2 and~3a) relative to the campus.}
\label{fig:map}
\end{figure}

LCIA quantifies both components using \emph{characterization factors} that map land area to biodiversity impact. The standard metric is the \emph{potentially disappeared fraction} (PDF) of global species, representing the share of species expected to be lost. An occupation factor gives the PDF per square meter occupied for one year; a transformation factor gives the PDF$\cdot$yr per square meter transformed. In 2023, UNEP's Global Guidance for Life Cycle Impact Assessment (GLAM) published characterization factors across 825 \emph{ecoregions} (regions with distinct climates and biota), five land-use types (cropland, pasture, plantation, managed forest, and urban land), and three \emph{intensity} levels (minimal, light, and intense)~\cite{scherer2023glam}. For example, \emph{Urban, Light} land retains partial vegetation, whereas \emph{Urban, Intense} land is largely paved or built over. Because regions vary widely in species richness and in how many are found nowhere else, one hectare of developed land can have 100$\times$ more impact in one ecoregion than in another. Across the 15 US ecoregions hosting the datacenters we study, this factor varies by 44$\times$ (\cref{fig:map}).

\subsection{The Land Behind Electricity}
\label{sec:bg-elec}

\begin{figure}[t]
\centering
\includegraphics[width=\columnwidth]{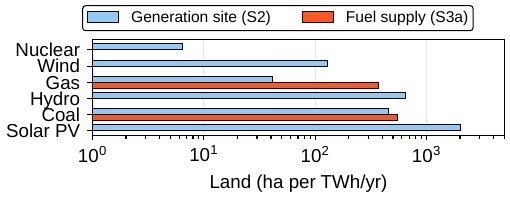}
\caption{Median land per unit of electricity by source~\cite{lovering2022luie}, split into the power plant (Scope~2) and its fuel supply (Scope~3a), on a log scale.}
\label{fig:luie}
\end{figure}

Electricity generation technologies vary widely in land requirements. Per TWh generated annually, the median nuclear plant occupies 7.1~ha, the median ground-mounted solar farm 2,000~ha, and the median biomass supply 58,000~ha~\cite{lovering2022luie}. They also differ in \textit{where} that land is located. As shown in~\cref{fig:luie}, solar, wind, and hydropower occupy nearly all their land at the power plant, whereas fossil fuels occupy most of theirs upstream in mines, gas wells, and pipelines; fuel supply accounts for over 90\% of natural gas land and 55\% of coal land~\cite{lovering2022luie}.

Land also scales differently from carbon or water. Whereas carbon emissions and cooling water consumption scale with electricity generation (MWh), land scales with generation \emph{capacity}, the most power it can produce at once (MW), as a plant occupies its site continuously regardless of dispatch. Because grids size capacity to meet annual \emph{peak} demand, grid land requirements are governed by peak load rather than total energy.

\subsection{Datacenters and Land}
\label{sec:bg-dc}

\begin{figure}[t]
\centering
\includegraphics[width=\columnwidth]{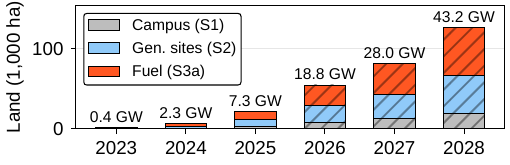}
\caption{Power of US AI datacenters at year end~\cite{epoch2026dc} and the land it implies in Scopes~1, 2, and~3a, using our average land per MW (0.45, 1.07, and 1.38~ha/MW). Hatched bars show announced plans beyond November 2026.}
\label{fig:growth}
\end{figure}

As shown in \cref{fig:growth}, US AI datacenters could reach 43.2~GW by 2028. At the land per MW measured in \cref{sec:results} \cref{sec:results}, this capacity would occupy roughly 125,000~ha across campuses, power plants, and fuel supply chains. Five-sixths of it would lie outside the fence. Reporting frameworks such as EFRAG~\cite{efrag2026e4}, TNFD~\cite{tnfd2026status}, and ISSB~\cite{issb2026nature} increasingly require companies to disclose supply-chain land use. However, operators lack a standard method for allocating shared grid and fuel-supply land to individual facilities.

Prior computing studies evaluate datacenter land in two ways, neither of which quantifies datacenter land use impact. The first measures raw area. A UN University report estimates that global datacenter electricity use in 2025 occupied 6,900~km$^2$ of land~\cite{unu2026ai}, while satellite analyses indicate that large US campuses are built primarily on farmland and already developed land~\cite{janosov2026ndvi}. \citet{bolanos2026aidc} compile the land of recent US AI datacenter projects alongside dedicated power plants and transmission lines, without allocating land across facilities or weighting by ecological sensitivity. \citet{attennia2025shifting} incorporate campus and power plant area into workload shifting objectives, but omit fuel supply, peak capacity, and ecosystem differences.

The second body of work comprises LCAs of AI and ICT services, which report land use as one of several impact categories. \citet{schommer2026llm} evaluate LLaMA~3.1 and GPT-4 using the EU Environmental Footprint (EF) 3.1 method~\cite{andreasi2023updated}, finding that electricity generation dominates both land use and water consumption. \citet{falk2026morethancarbon} assess an Nvidia A100 GPU and attribute its manufacturing land use largely to copper in cooling components. \citet{lopezlondono2024software} evaluate an ICT service with ReCiPe~2016~\cite{huijbregts2016recipe}, finding that datacenters, modeled solely by energy use, account for under 10\% of most impacts. These LCAs leave four gaps: \textbf{(1)}~they evaluate a model, GPU, or service rather than a datacenter, excluding the campus itself; \textbf{(2)}~they use the average land of a whole grid, such as North America~\cite{schommer2026llm} or Ireland~\cite{lopezlondono2024software}, allocating land by annual energy rather than peak demand without disaggregating individual power plants and fuel supply; \textbf{(3)}~their indicators do not quantify species loss or weight land by ecoregion; and \textbf{(4)}~they treat land use as a secondary indicator without analyzing how siting, contracts, or campus design affect it. Consequently, no prior work quantifies off-site datacenter land use impact using measured plant footprints, peak-based allocation, and ecoregion-specific weighting.

\subsection{Motivation: Land Beyond the Fence}
\label{sec:bg-motiv}

\begin{figure}[t]
\centering
\includegraphics[width=\columnwidth]{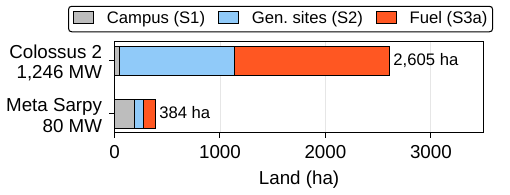}
\vspace{-0.2in}
\caption{Land inside and outside the fence for two datacenters: the campus (Scope~1), its share of grid power plants (Scope~2), and their fuel supply (Scope~3a).}
\label{fig:motivation}
\end{figure}

As shown in \cref{fig:motivation}, two datacenters illustrate why campus area is misleading. xAI's Colossus~2 in Memphis draws 1,246~MW on a 50~ha campus. Meta's Sarpy datacenter in Nebraska draws 80~MW on a 186~ha campus. We take their power from Epoch AI~\cite{epoch2026dc} and their area from the outlines in the IM3 datacenter atlas~\cite{im3atlas}. Based on campus area inside the fence alone, Sarpy is nearly 4$\times$ larger.

Once off-site land is included, however, this ranking reverses. Under peak-based allocation, the power plants serving Colossus~2 occupy nearly 1,100~ha (22$\times$ its campus), compared with 90~ha for Sarpy (half its campus). Adding upstream mines, wells, and pipelines brings Colossus~2 to 2,605~ha, nearly 7$\times$ Sarpy's 384~ha. Campus area alone therefore cannot identify which facility has the larger land footprint. Doing so requires principled rules for four questions: which off-site land counts, how to account for historical land conversion, how to allocate shared grid land across users, and how to weight each hectare by local ecosystem sensitivity. In \cref{sec:framework}, we present \sysname{}, a framework that derives each rule from physical properties of land and power systems, enabling consistent comparisons across locations and grids.
\section{The \sysname{} Framework}
\label{sec:framework}

\sysname{} builds on two observations: (1) most land supporting an AI datacenter lies in the power system sized for its peak demand, and (2) ecological impact depends on both location and conversion age. This section derives five accounting requirements (R1--R5) from the physical properties of land (\cref{sec:properties}), defines four land \emph{scopes} (\cref{sec:scopes}), formulates the land use impact model (\cref{sec:impact}), specifies how shared grid land is allocated (\cref{sec:allocation}), and decomposes the resulting impact into actionable decision levers (\cref{sec:decomposition}). \cref{fig:overview} summarizes the framework.

\definecolor{hOrange}{HTML}{F9D5BD}\definecolor{hYellow}{HTML}{FBE8AE}\definecolor{hGreen}{HTML}{D7EACB}\definecolor{hBlue}{HTML}{D8E1F0}
\definecolor{aOrange}{HTML}{E8650A}\definecolor{aBlue}{HTML}{1F77B4}\definecolor{bodyBlue}{HTML}{F3F6FB}
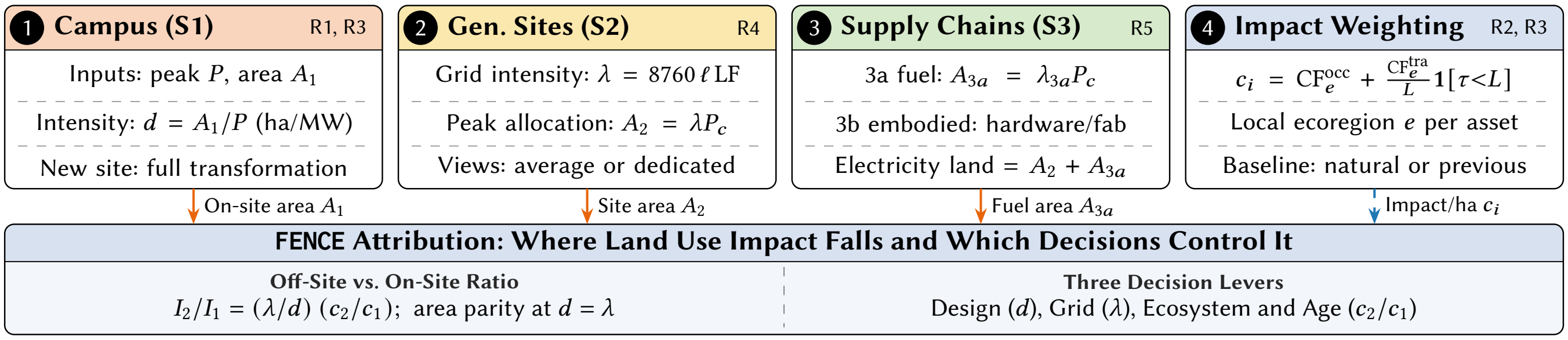
\begin{figure*}[t]
\centering
\resizebox{\textwidth}{!}{%
\begin{tikzpicture}[x=1cm, y=1cm, font=\sffamily\small,
  num/.style={circle, fill=black, text=white, inner sep=0.4pt, font=\sffamily\small, minimum size=11pt},
  hd/.style={font=\sffamily\normalsize\bfseries, anchor=west},
  bd/.style={align=center, text width=4.1cm, inner sep=0pt},
  req/.style={font=\sffamily\footnotesize, anchor=east},
  subhd/.style={font=\sffamily\footnotesize\bfseries, text=black!85},
  arrO/.style={-{Stealth[length=1.8mm]}, aOrange, line width=0.75pt},
  arrB/.style={-{Stealth[length=1.8mm]}, aBlue, line width=0.75pt, dashed}]
\def\H{2.06}
\newcommand{\panel}[5]{%
  \begin{scope}\clip[rounded corners=3pt] (#1,0) rectangle ++(4.25,-\H); \fill[#2] (#1,0) rectangle ++(4.25,-0.5); \end{scope}
  \draw[rounded corners=3pt, line width=0.45pt] (#1,0) rectangle ++(4.25,-\H);
  \draw[line width=0.35pt] (#1,-0.5) -- ++(4.25,0);
  \node[num] at (#1+0.25,-0.25) {#3}; \node[hd] at (#1+0.44,-0.25) {#4}; \node[req] at (#1+4.18,-0.25) {#5};}
\newcommand{\sep}[2]{\draw[dashed, line width=0.3pt, black!45] (#1+0.15,#2) -- ++(3.95,0);}
\newcommand{\rows}[4]{%
  \node[bd] at (#1,-0.79) {#2}; \node[bd] at (#1,-1.33) {#3}; \node[bd] at (#1,-1.82) {#4};}

\panel{0}{hOrange}{1}{Campus (S1)}{R1, R3}             \sep{0}{-1.08}\sep{0}{-1.58}
\rows{2.125}{Inputs: peak $P$, area $A_1$}{Intensity: $d = A_1/P$ (ha/MW)}{New site: full transformation}

\panel{4.43}{hYellow}{2}{Gen.\ Sites (S2)}{R4}          \sep{4.43}{-1.08}\sep{4.43}{-1.58}
\rows{6.555}{Grid intensity: $\lambda = 8760\,\ell\,\mathrm{LF}$}{Peak allocation: $A_2 = \lambda P_c$}{Views: average or dedicated}

\panel{8.86}{hGreen}{3}{Supply Chains (S3)}{R5}        \sep{8.86}{-1.08}\sep{8.86}{-1.58}
\rows{10.985}{3a fuel: $A_{3a} = \lambda_{3a} P_c$}{3b embodied: hardware/fab}{Electricity land $= A_2 + A_{3a}$}

\panel{13.29}{hBlue}{4}{Impact Weighting}{R2, R3}         \sep{13.29}{-1.08}\sep{13.29}{-1.58}
\rows{15.415}{$c_i = \mathrm{CF}^{\mathrm{occ}}_{e} + \frac{\mathrm{CF}^{\mathrm{tra}}_{e}}{L}\mathbf{1}[\tau{<}L]$}{Local ecoregion $e$ per asset}{Baseline: natural or previous}

\def\T{-2.46}\def\B{-3.70}
\begin{scope}\clip[rounded corners=3pt] (0,\T) rectangle (17.54,\B); \fill[bodyBlue] (0,\T) rectangle (17.54,\B); \fill[hBlue] (0,\T) rectangle (17.54,\T-0.42); \end{scope}
\draw[rounded corners=3pt, line width=0.45pt] (0,\T) rectangle (17.54,\B); \draw[line width=0.35pt] (0,\T-0.42) -- (17.54,\T-0.42);
\node[font=\sffamily\normalsize\bfseries] at (8.77,\T-0.21) {\sysname{} Attribution: Where Land Use Impact Falls and Which Decisions Control It};
\draw[dashed, line width=0.35pt, black!50] (8.77,\T-0.48) -- (8.77,\B+0.08);

\node[subhd] at (4.385,\T-0.64) {Off-Site vs.\ On-Site Ratio};
\node at (4.385,\T-0.96) {$I_2/I_1 = (\lambda/d)\,(c_2/c_1)$;\; area parity at $d = \lambda$};

\node[subhd] at (13.155,\T-0.64) {Three Decision Levers};
\node at (13.155,\T-0.96) {Design ($d$), Grid ($\lambda$), Ecosystem and Age ($c_2/c_1$)};

\draw[arrO] (2.125,-\H) -- node[right, font=\sffamily\footnotesize, text=black] {On-site area $A_1$} (2.125,\T);
\draw[arrO] (6.555,-\H) -- node[right, font=\sffamily\footnotesize, text=black] {Site area $A_2$} (6.555,\T);
\draw[arrO] (10.985,-\H) -- node[right, font=\sffamily\footnotesize, text=black] {Fuel area $A_{3a}$} (10.985,\T);
\draw[arrB] (15.415,-\H) -- node[right, font=\sffamily\footnotesize, text=black] {Impact/ha $c_i$} (15.415,\T);
\end{tikzpicture}}
\caption{Overview of \sysname{}. Panels~1--3 measure land area in each scope (solid orange arrows). Panel~4 weights each hectare by its ecoregion and by the age of the facility on it (dashed blue arrow). The bottom row shows where impact falls and which decision controls each factor. R1--R5 are the requirements in \cref{sec:properties}.}
\label{fig:overview}
\end{figure*}

\subsection{Properties of Land and Requirements}
\label{sec:properties}

Land differs from carbon and water in five physical properties, each implying a requirement (R1--R5) for consistent datacenter land use accounting.

\textbf{R1: Account for occupation annually.} Unlike a one-time CO$_2$ emission, a campus or solar farm occupies the same land throughout its operating life. An accounting framework must therefore treat occupation as an annual impact, separate from the one-time impact of initial transformation.

\textbf{R2: Weight each site by its local ecosystem.} Converting a species-rich forest causes far greater biodiversity loss than converting arid scrubland, and protecting land elsewhere does not offset local habitat loss. Each site must therefore be weighted by its own ecoregion.

\textbf{R3: Specify transformation attribution and baseline land cover.} Ecosystems recover over decades: much grid land was converted generations ago, whereas a new AI campus converts land today. An accounting framework must specify which facility bears transformation impact and whether conversion is measured relative to natural land or prior land use (e.g., cropland).

\textbf{R4: Allocate shared grid land by peak demand.} As \cref{sec:bg-elec} explains, grid land requirements are governed by the generation capacity sized for annual peak load. Each consumer's share should therefore reflect its contribution to peak demand rather than annual energy consumption.

\textbf{R5: Account for upstream fuel supply separately.} Over half of coal power's land and over 90\% of natural gas power's land lie in mines, wells, and pipelines~\cite{lovering2022luie}. Fuel supply therefore requires its own scope; otherwise, the land footprint of fossil generation is understated.

\subsection{Four Land Scopes}
\label{sec:scopes}

Carbon and water accounting both partition an organization's footprint into three scopes: direct sites (Scope~1), purchased electricity (Scope~2), and the remaining supply chain (Scope~3)~\cite{ghgprotocol,jiang2025thirstyflops,walker2026waterscopes}. \sysname{} retains this structure for reporting compatibility, but splits Scope~3 into two sub-scopes to satisfy R5. We denote the land area in each scope by $A_1$, $A_2$, $A_{3a}$, and $A_{3b}$:

\begin{itemize}
\item \textbf{Scope 1 (Campus):} land inside the fence, including server buildings, substations, on-site generators, cooling infrastructure, access roads, and buffer land, counted from the start of construction.

\item \textbf{Scope 2 (Generation sites):} land occupied by serving power plants, including solar arrays, wind turbine pads and access roads, reservoirs, and gas or nuclear plant sites.

\item \textbf{Scope 3a (Fuel supply):} land occupied by the mines, gas wells, processing plants, and pipelines supplying fuel to Scope~1 and~2 generators.

\item \textbf{Scope 3b (Embodied hardware):} land occupied by the mines and factories producing servers, chips, and buildings.
\end{itemize}

\textbf{Why split Scope~3?} Scope~3a belongs to electricity generation and scales with Scope~2 power plants. Scope~3b follows an independent hardware supply chain. Reporting Scope~2 alone would miss over 90\% of natural gas land under literature medians~\cite{lovering2022luie}, and 96\% using our measured gas-plant footprints (\cref{sec:setup}). By contrast, Scope~2 already captures nearly all solar and wind land. We therefore report Scope~3a alongside Scope~2 and refer to their sum ($A_2 + A_{3a}$) as \emph{electricity land}. We do not evaluate Scope~3b in this paper because public data do not yet link servers and chips the mines and factories that supply them.

\subsection{Land Use Impact Model}
\label{sec:impact}

A hectare's impact depends on how long it is occupied, how rich the ecosystem it replaced was, and how long ago it was transformed. Therefore, \sysname{} assigns an annual occupation impact to every hectare, amortizes one-time transformation impact over a facility's design life, and weights both by ecoregion.

\textbf{Occupation and transformation (R1, R2).} We adopt characterization factors from UNEP's Global Guidance for Life Cycle Impact Assessment (GLAM) (\cref{sec:bg-lcia})~\cite{scherer2023glam}, the international consensus method providing both occupation and transformation factors across 825 ecoregions. As in \cref{sec:bg-lcia}, \emph{transformation} means converting land from its natural cover (e.g., forest or grassland) to a human land use. Occupying an area $A$ of land use type $k$ in ecoregion $e$ incurs an annual occupation impact with factor $\CFocc_{e,k}$ (PDF/m$^2$). Transforming it incurs a one-time transformation impact with factor $\CFtra_{e,k}$ (PDF$\cdot$yr/m$^2$). We refer to the resulting annualized value $I$ as \emph{land use impact}.

\textbf{When transformation is charged (R3).} Carbon accounting spreads the emissions from land use change over a fixed period and counts none after it~\cite{bsi2011pas2050,ghg2026lsr}. Inspired by this rule, and to express the yearly and the one-time harm in the same unit, harm per year, we spread the transformation harm evenly over the design life $L$ of the facility the land was transformed for, and count none after it:

\textbf{Amortizing transformation impact (R3).} In carbon accounting, one-time carbon emissions from land conversion are amortized over a fixed period and set to zero thereafter~\cite{bsi2011pas2050,ghg2026lsr}. By analogy, and to express annual occupation and one-time transformation in the same unit (impact per year), we amortize transformation impact evenly over the facility's design life $L$:
\begin{equation}
I = A\,\CFocc_{e,k} + \frac{A\,\CFtra_{e,k}}{L}\cdot \mathbf{1}[\tau < L] \quad [\mathrm{PDF\cdot yr\ per\ yr}],
\label{eq:impact}
\end{equation}
where $\tau$ is the facility's age and $\mathbf{1}[\cdot]$ is 1 when the condition holds and 0 otherwise. A plant past its design life ($\tau \geq L$) incur only occupation impact. Across the 12 grids we study, 2--58\% of Scope~2 land belongs to such plants (\cref{fig:vintage} in~\cref{sec:app-data}).

\textbf{What the land was before (R3).} GLAM measures transformation relative to the natural state (e.g., forest or grassland), which we call the \emph{natural reference}. In practice, however, siting decisions convert land from its prior use (e.g., cropland) rather than pristine habitat. Let $k_0$ denote the prior land use type and $k$ the post-construction type. Only transformation impact depends on $k_0$, since occupied land remains prevented from natural recovery regardless of prior use. This gives the \emph{net land use impact} $I^{\mathrm{net}}$:
\begin{equation}
I^{\mathrm{net}} = A\,\CFocc_{e,k} + \frac{A\,\max(\CFtra_{e,k} - \CFtra_{e,k_0},\,0)}{L}.
\label{eq:net}
\end{equation}
We give no credit when the new use has lower impact than the prior use, because the previous use such as farming may move elsewhere. Since prior land cover is unknown for most power plant sites, we use the natural reference as our default and report $I^{\mathrm{net}}$ when prior land use is known. This happens for solar farms, which are often built on former cropland: the solar farms that Meta contracted for its Huntsville datacenter (\cref{sec:cwl}) and solar contracts on former cropland to reduce impact (\cref{sec:strategies}).

\subsection{Allocating Shared Grid Land}
\label{sec:allocation}

Most datacenters draw electricity from a shared grid. Carbon accounting addresses this through two choices: how to size each user's share, and which generators to include (grid average or contracted plants)~\cite{sotos2015scope2}. We make the same two choices for land: the \emph{basis}, which determines share size, and the \emph{view}, which specifies which plants are counted.

\textbf{Basis: peak demand vs.\ annual energy (R4).} Consider a grid region managed by a single operator, known in the US as a \emph{balancing authority} (hereafter a \emph{grid}). Let $\ell$ be its Scope~2 land per MWh generated annually, $D$ its annual demand (MWh), and $\hat{D}$ its peak demand (MW). A grid operating continuously at peak would consume $8760\,\hat{D}$; its \emph{load factor} $\mathrm{LF} = D / (8760\,\hat{D})$ is therefore its average-to-peak demand ratio. A datacenter with peak power $P$ and utilization $u$ (average power divided by $P$) consumes $E = 8760\,u\,P$ annually. The conventional \emph{energy basis} allocates land in proportion to $E$: $A_2^{\mathrm{energy}} = \ell E$.

To satisfy R4, \sysname{} adopts a \emph{capacity basis}, allocating land in proportion to a datacenter's contribution to grid peak, mirroring how utilities allocate generation capital costs across customers~\cite{nrri1992costallocation}:
\begin{equation}
A_2 = \lambda\,P_c, \qquad \lambda = \ell\,\frac{D}{\hat{D}} = 8760\,\ell\,\mathrm{LF}.
\label{eq:capacity}
\end{equation}
Here $\lambda$ is the \emph{grid land intensity}, the Scope~2 hectares the grid occupies per MW of its peak. While land per MW of capacity is standard for individual plants~\cite{ong2013solar}, $\lambda$ generalizes it to an entire grid. Like grid carbon intensity, $\lambda$ evolves over time, so we recompute it annually from that year's generators, generation, and peak load (using 2025 data). $P_c$ is the power for which the datacenter is charged: either its actual load $P$ during grid peak, or its contracted capacity $C$. The two bases differ by
\begin{equation}
\frac{A_2^{\mathrm{cap}}}{A_2^{\mathrm{energy}}} = \frac{P_c}{P}\cdot\frac{\mathrm{LF}}{u}.
\end{equation}
Because AI datacenters operate near full capacity year-round, their utilization exceeds the grid load factor ($u > \mathrm{LF}$). With $P_c = P$, the capacity basis therefore assigns them less land per MWh than the energy basis, whereas a facility reserving far more capacity than it uses ($C/P > u/\mathrm{LF}$) is charged more. We use $P_c = P$ by default and evaluate the energy basis in \cref{sec:app-data}.

\textbf{View: grid average, dedicated, or marginal.} 
The \emph{average view} allocates a share of all plants in the serving grid (\cref{eq:capacity}), capturing the land required to supply the electricity a datacenter currently draws; this is our default. The \emph{dedicated view} accounts for specific plants built or contracted for the datacenter, including power purchase agreements with physical delivery, dedicated off-site plants, and on-site turbines; this view evaluates how procurement alters land impact (\cref{sec:cwl,sec:strategies}). These two views mirror the location-based and market-based methods of carbon accounting~\cite{sotos2015scope2}, except that, under R2, renewable energy certificates not tied to a physical plant do not count. The \emph{marginal view} would count the new power plants that a new datacenter causes the grid to build; we leave this to future work.

\subsection{Decision Levers}
\label{sec:decomposition}

Let \emph{campus land intensity} $d = A_1 / P$ denote campus area $A_1$ (\cref{sec:scopes}) per MW of datacenter power $P$, where lower $d$ indicates higher density. With $P_c = P$, the ratio of power plant land to campus land compares two intensities in the same units:
\begin{equation}
\frac{A_2}{A_1} = \frac{\lambda}{d}.
\label{eq:ratio_area}
\end{equation}
Let $c_i = I_i / A_i$ be the annual land use impact per hectare in Scope~$i$. The impact ratio decomposes into three terms ($\lambda$, $d$, and $c_2/c_1$):
\begin{equation}
\frac{I_2}{I_1} = \frac{\lambda}{d}\cdot\frac{c_2}{c_1}.
\label{eq:ratio_bio}
\end{equation}
Each term corresponds to a distinct decision lever: campus design governs $d$ through rack density and site layout; siting and power procurement govern $\lambda$ through grid and contract selection; local ecosystem sensitivity and facility age govern $c_2/c_1$. Power management governs $P_c$. When $P_c < P$, \cref{eq:ratio_area} becomes $A_2/A_1 = (\lambda/d)(P_c/P)$. The same decomposition holds for electricity land when Scope~3a is included with Scope~2.

Three implications follow. \circled{1} Because $\lambda$ is independent of $d$, increasing campus density reduces Scope~1 area without altering power plant land $\lambda P$. \circled{2} Whenever $d < \lambda$, off-site power plant land outside the fence exceeds campus land inside it. \circled{3} Taking logarithms turns \cref{eq:ratio_bio} into an additive decomposition, enabling us to quantify how much each factor explains the differences among datacenters (\cref{sec:results}).
\section{Evaluation Methodology}
\label{sec:setup}

We apply \sysname{} to operating US AI datacenters using public data (\cref{tab:data} in~\cref{sec:app-data}) to answer four research questions:
\begin{itemize}[leftmargin=2.7em,labelwidth=2.4em,labelsep=0.3em,align=left,itemsep=1.5pt]
\item[\textbf{RQ1}] \textbf{Campus land and validation:} How much land do campuses occupy, what was their prior land cover, and how accurate are \sysname{}'s land use inputs?
\item[\textbf{RQ2}] \textbf{Off-site land:} How large is electricity land compared to the campus, what determines its impact, and do raw area metrics suffice?
\item[\textbf{RQ3}] \textbf{Power contracts and tradeoffs:} How do dedicated solar and gas contracts change land use impact, carbon emissions, and water consumption?
\item[\textbf{RQ4}] \textbf{Mitigation levers:} How much can campus design, power management, and solar contracts reduce land use impact today, and how much can siting save for the next 10~GW?
\end{itemize}

\subsection{AI Datacenters and Their Campuses}
\label{sec:sample}

Epoch AI lists 60 operating US AI datacenters reporting current power $P > 0$, totaling 12.9~GW across 59 distinct sites~\cite{epoch2026dc}. Because Epoch AI provides street addresses without property boundaries, we manually match each site to a parcel boundary in the IM3 Open Source Data Center Atlas~\cite{im3atlas}, a public dataset of US datacenter buildings and properties. IM3 covers 49 sites, 10 of them with building outlines only (\cref{sec:app-nlcd}).

To cross-check IM3 and fill gaps, we also delineate each campus from Annual NLCD~\cite{nlcd}, the US federal land cover product, by identifying construction-induced land cover change (\cref{sec:app-nlcd}). We use the NLCD boundary wherever IM3 is missing or incomplete.

We exclude 17 datacenters (3.6~GW) whose campus has no reliable outline in either source. Most of them reuse older sites, including four former cryptocurrency mines and several former industrial plants (\cref{tab:excluded}). This leaves 42 datacenters that draw 9.4~GW, 72.45\% of the tracked power. For each campus, we identify the land's previous use ($k_0$) from the NLCD year just before its developed share rose 10 percentage points above its 2001 level.

\subsection{Power-Plant Land and Weighting}
\label{sec:plantland}

\textbf{Power-plant land.} For each power plant $p$, we obtain 2025 generation $G_p$ from the US Energy Information Administration (EIA) Form~923~\cite{eia923} and multiply it by the source-specific median land intensity $\LUIE_s$ from~\citet{lovering2022luie}, a widely used review that harmonizes land estimates across studies into consistent units and boundaries. We split each plant's land into its site (Scope~2) and fuel supply (Scope~3a) using that review's shares: fuel supply accounts for 90\% of gas land, 55\% of coal land, and 10\% of nuclear land, with the remainder at the plant site. Solar, wind, and hydropower require no fuel, so all of their land falls in Scope~2. For solar and gas whose plant sites we can measure directly, we replace literature medians with measured values:
\begin{itemize}
\item \emph{Solar:} We match 5,351 utility-scale solar farms to their ourlines in the US Large-Scale Solar Photovoltaic Database (USPVDB)~\cite{uspvdb} and divide each farm's area by its 2025 generation. Unmatched farms take their grid's generation-weighted average.
\item \emph{Gas:} We delineate 60 new gas plants ($\geq 50$~MW) built in 2004--2022 on previously undeveloped land using the same NLCD method applied to campuses (\cref{sec:app-nlcd}). Their median site uses 14~ha per TWh of annual generation.
\end{itemize}

To test generalization, \cref{sec:validation} evaluates these measured values out of sample against the actual land of newer plants excluded from estimation. Because the locations of mines and wells supplying each plant are not public, we weight Scope~3a land by the plant's ecoregion for grid-average results, and by the supplying gas basin for dedicated gas cases (\cref{sec:app-cases}).

\textbf{Ecoregion, plant age, and peak demand.} We map each campus and power plant to its WWF ecoregion~\cite{olson2001teow}, matching the 825 ecoregions in GLAM. EIA Form~860 gives the year each plant began operating~\cite{eia860}. For each plant, we charge transformation harm only for the share of capacity younger than its design life $L$ (\cref{tab:params}). We assign each datacenter to the grid that runs most of its ten nearest plants, which gives 12 grids in total. We take each grid's peak $\hat{D}$ as its 99.9th-percentile hourly demand in 2025 from EIA Form~930~\cite{eia930}. Their load factors range from 0.49 to 0.72. For the open dataset, we compute $\lambda$ the same way for 52 US grids with hourly demand in EIA Form~930 (\cref{sec:app-grids}). 

\textbf{Impact factors and case studies.} We use global average characterization factors from GLAM v1.0.1~\cite{scherer2023glam,scherer2026glamdata}. Because GLAM lacks a dedicated category for energy facilities and prior LCAs model solar farms as industrial land retaining partial vegetation~\cite{ieapvps2020}, we classify solar arrays as \emph{Urban, Light}, and campuses and all other plants as \emph{Urban, Intense} (\cref{tab:params}). For RQ3, we examine three datacenters with dedicated power: Meta Huntsville (contracted solar, TVA grid), Meta Prometheus (dedicated gas plants, PJM grid), and OpenAI Stargate Abilene (on-site gas plus the ERCOT grid). We compare carbon, water, and land on a common species-loss scale using ReCiPe~2016~\cite{huijbregts2017recipe}, following prior work~\cite{shi2025fabric,shi2026birds}. We weight water consumption using AWARE (Available WAter REmaining) v2.0~\cite{boulay2018aware,seitfudem2025aware2}, the consensus LCA water-scarcity method, which scales each cubic meter consumed by local water scarcity to yield \emph{scarcity-weighted water consumption}.
\section{Evaluation Results}
\label{sec:results}

We evaluate the four research questions across the 42 operating US AI datacenters; each subsection opens with its main takeaway.

\subsection{RQ1: Campus Land and Validation}
\label{sec:validation}

\textit{Takeaway: The 42 campuses occupy 4,256~ha. Of this land, 65\% was cropland or pasture, but 13 campuses were built mostly on natural land. Campuses differ 60$\times$ in area per MW. We validate \sysname{} in two ways. Out of sample, our solar land predicts the total area of newer solar farms within 8\%, whereas the median from the literature overstates it nearly 2$\times$. In robustness tests, our main finding, that off-site impact exceeds on-site impact at most datacenters, holds with literature parameters, five alternative GLAM factor sets, and 2,000 Monte Carlo draws.}

\begin{figure}[t]
\centering
\includegraphics[width=\columnwidth]{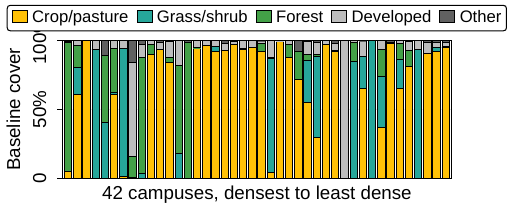}
\caption{Land cover of each campus before construction (Annual NLCD), ordered from the lowest to the highest campus area per MW $d$ (dense to spread out).}
\label{fig:cover}
\end{figure}

\textbf{Campus area and previous land use.} Together, the 42 campuses occupy 4,256~ha inside their fences. Before construction, 65\% of this land was cropland or pasture, 21\% grassland or shrubland, 7\% forest, and 6\% already developed (\cref{fig:cover}). This matches satellite studies~\cite{janosov2026ndvi}. These shares, however, describe all campuses together, and individual campuses differ. At 13 campuses, most of the transformed land was natural, including 93\% shrubland at Stargate Abilene (Texas) and 93\% forest at Colossus~2 (Tennessee). Only two campuses sit predominantly on previously developed land.

As shown in~\cref{tab:all} (\cref{sec:appendix}), campus land intensity $d$ spans 60$\times$, from 0.04~ha/MW at Colossus~2 (1,246~MW on 50~ha) to 2.32~ha/MW at Meta Sarpy, with a median of 0.47~ha/MW and an interquartile range (IQR) of 0.27--0.87~ha/MW. Seven of the eleven least dense campuses belong to Meta.

\textbf{How we validate \sysname{}.} Because land use impact cannot be directly measured, there is no measured value to compare it with. We therefore validate \sysname{} in two ways: \emph{out-of-sample tests} evaluate our land area estimates on power plants excluded from estimation, and \emph{robustness tests} assess sensitivity to alternative inputs and characterization factors. Campus outlines are validated in \cref{sec:app-nlcd}.

\begin{figure}[t]
\centering
\includegraphics[width=\columnwidth]{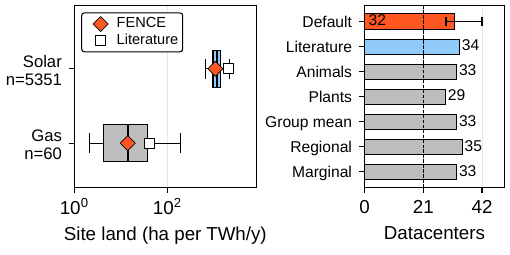}
\caption{Left: measured land per unit of electricity at US solar farms and new gas plants vs.\ \sysname{} inputs and literature medians. Right: datacenters (of 42) whose electricity land has a larger land use impact than the campus, under literature inputs (blue), other GLAM factor sets (gray), and 2,000 random draws. Whiskers: 5th--95th percentiles.}
\label{fig:validation}
\end{figure}

\textbf{Out-of-sample test 1: solar farms.} Solar farms without a USPVDB outline take the average solar land per TWh of their grid. To test these averages, we compute them solely from farms built through 2021 and predict the array area of 843 farms built in 2022--2023 by multiplying each farm's 2025 generation by its grid average. The predicted total area is 1.08$\times$ the actual area, within 8\%; the median error for a single farm is 21\%. By contrast, the literature median of 2,000~ha per TWh/yr~\cite{lovering2022luie} counts unused land inside each property and overstates actual area by 1.94$\times$ (\cref{fig:validation}, left). Our grid averages also predict the two TVA solar farms built for Meta Huntsville at 0.90$\times$ and 1.05$\times$ their USPVDB areas. Our solar land is thus accurate on farms it has not seen, while the literature median would nearly double solar land.

\textbf{Out-of-sample test 2: gas plants.} Our measured gas plant sites vary widely, with an IQR of 4--37~ha per TWh/yr (\cref{fig:validation}, left). Williams' two 200~MW Socrates plants for Meta occupy roughly 20~acres each~\cite{williams2025socrates}, or 0.4$\times$ our median of 14~ha per TWh/yr at an 80\% capacity factor. This variance has negligible effect on grid totals. The fuel supply of gas power occupies 369~ha per TWh/yr in the literature~\cite{lovering2022luie}, 26$\times$ our median plant site. Plant sites thus account for under 4\% of the land behind gas power, and errors in them barely change grid totals.

\textbf{Robustness test 1: literature parameters.} Replacing measured solar and gas land with literature medians raises Scope~2 area from 9,996 to 12,863~ha, but leaves datacenter rankings nearly unchanged (Spearman correlation $\rho = 0.995$) and increases the count of datacenters dominated by off-site impact only slightly, from 32 to 34 (\cref{fig:validation}, right).

\textbf{Robustness test 2: alternative impact factors.} We evaluate five alternative sets of GLAM characterization factors: animals only, plants only, an unweighted mean across species groups, regional instead of global species loss, and marginal rather than average factors. Across all five sets, electricity land dominates total impact at 29--35 datacenters, and campuses account for a median 24--34\% of total impact. Rankings remain stable across species groups ($\rho \geq 0.93$) but shift under regional ($\rho = 0.53$) or marginal ($\rho = 0.18$) factors, highlighting the need to report the chosen factor set when ranking individual facilities. Under every set, campus area remains weakly correlated with land use impact ($\rho \leq 0.46$).

\textbf{Robustness test 3: parameter uncertainty.} We draw 2,000 Monte Carlo samples of power plant land per unit of electricity, design lives, load factors, and campus outlines within their uncertainty ranges (\cref{sec:app-mc}). Electricity land exceeds campus impact at 29--42 datacenters (5th--95th percentiles; \cref{fig:validation}, right), and rankings stay close to our default ($\rho = 0.90$--$0.98$). At 30 datacenters, electricity land (off-site impact) dominates in at least 90\% of draws.

\subsection{RQ2: Land Beyond the Fence}
\label{sec:beyond}
\textit{Takeaway: Power plants occupy 2.3$\times$ as much land as the campuses, and fuel supply brings electricity land to 5.4$\times$. How densely a campus is built explains 57\% of the variation in the ratio of power-plant to campus impact, and its grid only 7\%. Campus area per MW is uncorrelated with land use impact per MW ($\rho = 0.01$).}

\begin{figure}[t]
\centering
\includegraphics[width=\columnwidth]{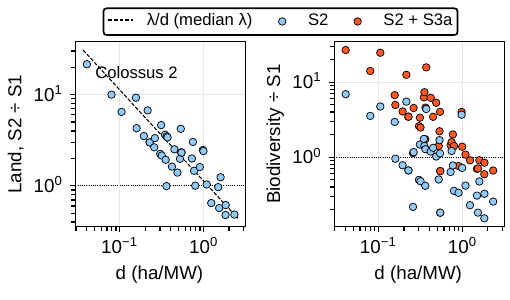}
\caption{Off-site land relative to the campus for 42 datacenters, against campus area per MW $d$ (lower $d$ means a denser campus). Left: area ratio for power plants ($A_2/A_1$); the dashed line shows $\lambda/d$ at the median $\lambda$. Right: land use impact ratio for power plants ($I_2/I_1$) and for electricity land ($I_{2+3a}/I_1$). The gray line marks equality.}
\label{fig:ratio}
\end{figure}

\textbf{Area versus land use impact.} Across the 12 grids, grid land intensity $\lambda$ varies 7$\times$, from 0.36~ha/MW (SRP) to 2.41~ha/MW (IPCO), mostly because of their shares of solar and hydropower. Under peak-based allocation, the 42 datacenters are allocated 9,996~ha of power plant land, 2.3$\times$ the 4,256~ha of campus area (0.48--22$\times$ per datacenter). Because campus intensity $d$ varies 60$\times$ while $\lambda$ varies only 7$\times$, campus density primarily determines whether on-site or off-site area dominates: $A_2/A_1$ declines nearly inversely with $d$ (\cref{fig:ratio}, left; log-log slope $-0.81$, $\rho = -0.81$). All 35 datacenters whose campus is denser than their grid ($d < \lambda$) have more power plant land outside the fence than campus land inside it.

When evaluated by land use impact rather than raw area, however, power plants exceed campus impact at only 18 of the 42 datacenters (median $I_2/I_1 = 0.75$; IQR: 0.37--1.4), despite exceeding campus area at 35. Each hectare of campus carries nearly 3$\times$ the annual impact of an average power plant hectare (median $c_2/c_1 = 0.35$) due to transformation timing (\cref{sec:impact}). Every AI campus is newly constructed with transformation impact amortized over 20 years. In contrast, 2--58\% of power plant land belongs to plants past their design life, which are charged only for occupying land. The transformation impact of the rest is amortized over 25--80 years.

Fuel supply moves the balance back outside the fence. Mines, wells, and pipelines add 12,929~ha, bringing electricity land to 22,925~ha, 5.4$\times$ the campus area. With fuel supply, off-site impact exceeds on-site impact at 32 of 42 datacenters (median 2.5$\times$; IQR: 1.1--4.9; \cref{fig:ratio}, right). Fossil fuel supply chains account for 56\% of total electricity land, a component omitted by analyses limited to generation sites. Overall, campuses contribute a median of only 28\% of total impact (range: 4--63\%).

\begin{figure}[t]
\centering
\includegraphics[width=\columnwidth]{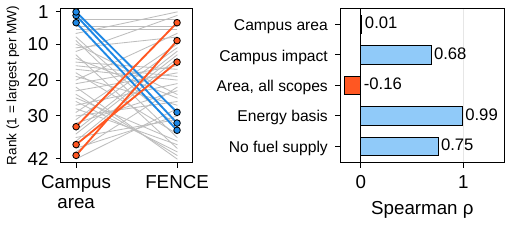}
\caption{Left: rank of each datacenter per MW by campus area ($d$) and by \sysname{} land use impact; the three largest rises (orange) and drops (blue) are highlighted. Right: rank correlation ($\rho$) of five simpler per-MW measures with \sysname{}.}
\label{fig:misrank}
\end{figure}

\textbf{What explains the ratio, and why simple measures fail.} Decomposing the variance of $\log(I_2/I_1)$ via \cref{eq:ratio_bio}, campus land intensity $d$ accounts for 57\% of the variation in $I_2/I_1$ across datacenters, $c_2/c_1$ accounts for 36\%, and $\lambda$ accounts for 7\%. Consequently, measures that leave out off-site land or ecoregion weighting rank facilities inaccurately (\cref{fig:misrank}). Campus area per MW ($d$), the measure used in zoning hearings, is uncorrelated with total land use impact per MW ($\rho = 0.01$): it misorders half of all datacenter pairs and misses six of the top ten highest-impact sites. Three of the four least dense campuses drop to ranks 29--34 by land use impact, whereas Fairwater Atlanta rises from rank~41 to~9. Unweighted total area across all scopes also fails ($\rho = -0.16$), and weighting campus area alone recovers only part of the ranking ($\rho = 0.68$). Reliably ranking datacenters by their land use impact therefore requires both off-site electricity land and ecoregion-specific weighting.

\subsection{RQ3: Power Contracts and Tradeoffs}
\label{sec:cwl}

\textit{Takeaway: Dedicated power contracts shift carbon and land impacts in opposite directions, and what the land was before matters more than its area. Across all 42 datacenters, land use causes nearly as much species loss as water consumption over a 100-year horizon, and 16\% of total loss over 20 years. Locations with low land use impact tend to exhibit high scarcity-weighted water consumption.}

\begin{figure}[t]
\centering
\includegraphics[width=\columnwidth]{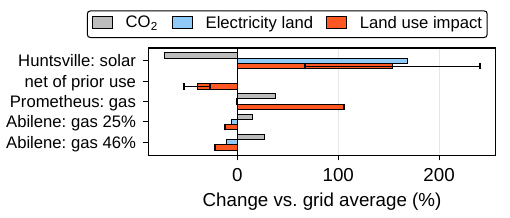}
\caption{Change in CO$_2$ from operation, electricity land (Scopes~2+3a), and land use impact with dedicated power instead of the grid average. Huntsville: contracted solar (73\% of demand); Prometheus: gas plants serving only the datacenter (90\%); Abilene: on-site gas (25\% or 46\%) plus ERCOT. Solar bars span \emph{Urban, Light} to \emph{Urban, Intense}.}
\label{fig:dedicated}
\end{figure}

\textbf{Dedicated solar versus gas.} \cref{fig:dedicated} compares dedicated power contracts at three datacenters against their grid averages (Scopes~2+3a on an energy basis; details in \cref{sec:dedicated}). At Meta Huntsville, two contracted solar farms (957~ha, supplying 73\% of demand) reduce operational CO$_2$ by 73\% but expand electricity land from 397 to 1,066~ha. Under the natural reference, land use impact rises by 67\% (solar as \emph{Urban, Light}) to 240\% (as \emph{Urban, Intense}). NLCD records, however, show that the two farms replaced land that was 99.9\% and 72\% cropland. Measured relative to cropland (\cref{eq:net}), transformation impact drops to 8\% of its natural reference value, reducing total land use impact 27--53\% \emph{below} the TVA grid average. This agrees with field studies of solar farms on former farmland~\cite{walston2024pollinator}. Had the farms replaced forest, subtracting the previous use would remove little of the transformation impact, and the increase would persist.

For dedicated gas generation, most land requirements shift upstream to fuel extraction. At Meta Prometheus, the gas plants occupy 16~ha, but their fuel supply requires roughly 1,100~ha; relative to PJM, operational CO$_2$ rises 38\% and land use impact doubles because the nearest gas basin lies in Appalachian forests 4$\times$ more sensitive than the campus ecoregion. At Stargate Abilene, the opposite occurs: on-site gas raises CO$_2$ but saves 286~ha (at a 46\% share) and reduces land use impact by displacing ERCOT solar with gas from the nearby Permian grassland basin.

\textbf{Comparing carbon, water, and land.} Following prior work~\cite{shi2025fabric,shi2026birds}, we use ReCiPe~2016~\cite{huijbregts2017recipe} to place carbon, water, and land (Scopes~1, 2, and~3a) across all 42 datacenters on a common species-loss scale (\cref{fig:endpoint} in~\cref{sec:setup-cwl}). Over 100 years, climate change accounts for 93\% of combined species loss, while land use (3.5\%) is comparable to water consumption (4.0\%). Over 20 years, land's share rises to 16\% overall (and up to 45\% at a single facility), as shorter horizons capture less of the long-term damage from warming. Over 1,000 years, warming causes over 99\%.

\begin{figure}[t]
\centering
\includegraphics[width=\columnwidth]{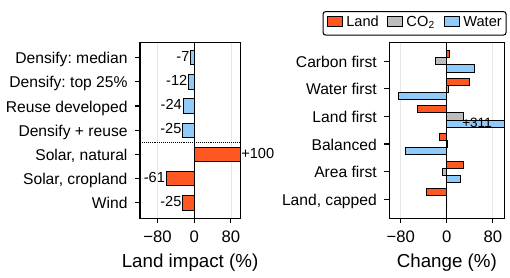}
\caption{Left: change in total land use impact of the 42 datacenters from campus design (blue) and from contracts that match annual demand with new solar or wind (orange). Right: change from siting the next 10~GW across the 42 locations under different goals, relative to today's pattern (values above 100\% labeled).}
\label{fig:strategies}
\end{figure}

As shown in~\cref{fig:cwl}, the 42 locations span 0.12--0.70 t CO$_2$/MWh, 3.2--278~m$^3$-eq/MWh of scarcity-weighted water consumption, and a 7.2$\times$ range in land use impact. Holding campus area per MW fixed at the median, land use impact correlates strongly and negatively with water ($\rho = -0.78$) and weakly with carbon ($\rho = -0.35$). Dry western grids have less sensitive land but scarce water, and humid southeastern grids the reverse. Therefore, no single location minimizes all three metrics; roughly half of the 42 locations (21--28 under 1\% input perturbations; 5th--95th percentiles) are Pareto-optimal across all three dimensions.

\subsection{RQ4: Ways to Reduce Land Use Impact}
\label{sec:strategies}

\textit{Takeaway: Campus design reduces total land use impact by at most 25\%, whereas solar contracts on former cropland reduce it by 61\%. Each 10\% reduction in peak grid demand lowers total impact by 7\%, but only under the capacity basis. Siting the next 10~GW with \sysname{} lowers land use impact by 36\% without raising carbon emissions or scarcity-weighted water consumption, whereas minimizing total land area increases impact by 29\%.}

We evaluate interventions across campus design ($d$), power management ($P_c$), power procurement ($\lambda$), and siting ($\lambda$ and $c$) against baseline total impact across Scopes~1, 2, and~3a (\cref{fig:strategies}).

\textbf{Campus design.} Because campuses represent 26\% of total impact, design interventions face a strict ceiling. Raising every campus to at least median density ($0.47$~ha/MW) or top-quartile density ($0.27$~ha/MW) lowers total impact by only 7\% or 12\%, respectively, even though campus area falls 53\%. Siting on previously developed land eliminates campus transformation impact and reduces total impact by 24\%; combining both interventions reaches 25\%.

\textbf{Power management.} Under the capacity basis, allocation tracks a datacenter's draw during grid peak rather than annual energy (\cref{eq:capacity}). Operators can therefore reduce allocated power plant land by curtailing or shifting flexible workloads during peak hours without reducing total compute; for example, Google's demand-response program for machine learning workloads~\cite{google2025demandresponse}. Each 10\% reduction in peak demand lowers total land use impact by 7.4\%, reflecting electricity land's 74\% share of total impact. The energy basis offers no credit for peak shaving because annual electricity consumption remains unchanged. Peak-based allocation thus rewards datacenters that deliver more compute within the same peak capacity, such as through server oversubscription~\cite{patel2024polca}.

\textbf{Power procurement.} Replacing grid electricity with new in-ecoregion solar or wind contracts matching annual demand eliminates operational CO$_2$, but land outcomes depend on previous land use (\cref{fig:strategies}, left). Solar built on natural land requires 75,000~ha (3.3$\times$ baseline electricity land) and doubles total land use impact. The same arrays sited on former cropland, evaluated under net impact (\cref{eq:net}), cut total impact by 61\% because converting cropland incurs minimal additional transformation impact. Wind contracts, counting only turbine pads and access roads, reduce impact by 25\%.

\textbf{Siting.} We evaluate siting 10~GW of new median-density capacity across the 42 locations (capped at 1~GW per site and 2.5~GW per grid) relative to the current geographic distribution (\cref{fig:strategies}, right). Single objective optimization induces tradeoffs: minimizing carbon cuts CO$_2$ by 19\% but raises land use impact by 4\% and scarcity-weighted water consumption by 48\%; minimizing water cuts scarcity-weighted water by 84\% but raises land use impact by 38\%; and minimizing land use impact cuts it by 51\% by shifting capacity to arid western grids, but quadruples scarcity-weighted water (+311\%) and raises CO$_2$ by 29\%.

Constrained optimization with \sysname{} (\emph{Land, capped}) minimizes land use impact while keeping carbon emissions and scarcity-weighted water consumption at or below baseline levels, achieving a 36\% reduction in land use impact without degrading either metric. Conversely, minimizing total land area per MW (\emph{Area first}) \emph{increases} land use impact by 29\%, as the lowest-area grids lie predominantly in forested eastern regions (PJM, SOCO, TVA, SCEG) with high per-hectare ecological sensitivity.
\section{Discussion}
\label{sec:discussion}

\textbf{Reporting and reducing impact.}
Counting campus land alone misses 72\% of land use impact at the median datacenter (\cref{sec:beyond}), and leaving out fuel supply hides most of the land behind gas power. \sysname{} gives companies a practical way to report land use under TNFD, ISSB, and SBTN~\cite{tnfd2026status,issb2026nature,sbtn2024land}. Land complements carbon rather than replacing it: carbon still causes most of the species loss (\cref{sec:cwl}), but siting for carbon alone raises land use impact (\cref{sec:strategies}).

\textbf{Grid planning.}
Grid land grows with peak demand, so reserving more grid capacity than a datacenter uses occupies extra power plant land (\cref{sec:allocation}). Flexible datacenters that lower power at the grid's peak could let existing grids serve large new loads with little new capacity~\cite{norris2025loadgrowth}, and thus with little new power plant land. Grid land intensity will also change as grids change: solar and wind occupy more land per unit of electricity than gas plant sites (\cref{fig:luie}), so land will matter more as they grow. Because land is local, the same account can also show which communities host the off-site land of a datacenter. Utilities now build plants for single datacenters~\cite{spg2025entergy}. Regulators can use \sysname{} to review the off-site land of such plans, alongside cost and carbon. \sysname{} is built on global data~\cite{lovering2022luie,scherer2023glam}, so it also applies outside the US and to other large loads, such as plants that make hydrogen from electricity.

\textbf{Limitations and future work.}
First, we exclude 17 datacenters whose campus has no reliable outline (\cref{sec:sample}). Second, power plants other than solar and gas, and all fuel supply, use literature medians, and we weight grid fuel-supply land at the power plant, because the routes that fuel takes are not public. Third, we use each datacenter's current power as its power at the grid's peak. Future work can model its power at each hour of the grid's peak, design scheduling that reduces land use impact while meeting performance targets, and add the marginal view and the land behind hardware (Scope~3b)~\cite{maus2026mining}.

\section{Related Work}
\label{sec:related}

\textbf{Environmental impact of computing.} Studies of sustainable computing have measured carbon and water, from operation and from making hardware~\cite{gupta2021chasing,gupta2022act,acun2023carbonexplorer}~\cite{siddik2021footprint,li2023thirsty,wu2025scarf,jiang2025thirstyflops}. FABRIC~\cite{shi2025fabric} and BIRDS~\cite{shi2026birds} measure the biodiversity impact of computing through carbon emissions and water consumption, but exclude land.

\textbf{Land in computing.} Prior work counts datacenter land focusing on area, from global electricity land~\cite{unu2026ai}, satellite images of campuses~\cite{janosov2026ndvi}, lists of AI datacenter projects~\cite{bolanos2026aidc}, or workload shifting~\cite{attennia2025shifting}, or reports it as a side result in LCAs of AI models and ICT services~\cite{schommer2026llm,falk2026morethancarbon,lopezlondono2024software}, using average grid land and indicators of soil quality~\cite{andreasibassi2023ef31} or cropland-equivalent area~\cite{huijbregts2017recipe} rather than species loss. \sysname{} shares grid land by peak demand, counts fuel supply as its own scope, and weights each hectare by ecoregion and age.

\textbf{Land of energy.} Energy studies estimate the land per unit of electricity for each source~\cite{lovering2022luie}, map solar arrays~\cite{ong2013solar,uspvdb}, and project how much land future energy systems will need~\cite{mcdonald2009sprawl,trainor2016sprawl}, all for whole grids. \sysname{} assigns this land to individual datacenters.

\section{Conclusion}
\label{sec:conclusion}

AI is turning datacenters into major users of land, and most of that land lies beyond the fence, at the power plants and fuel supply built to meet their peak demand. \sysname{} makes this land visible, measures its impact on nature, and ties it to campus design, power management, power contracts, and siting. We hope \sysname{} helps operators, utilities, and communities weigh land beside carbon and water, and grow the computing of the future without losing the ecosystems it depends on.

\appendix

\section*{Appendix Overview}
The appendices give the data and methods behind our evaluation:
\begin{itemize}
\item \textbf{\cref{sec:app-data}: Data and Parameters.} Public datasets (\cref{tab:data}), datacenters included and excluded (\cref{tab:excluded}), model parameters (\cref{tab:params}), the share of grid land at plants past their design life (\cref{fig:vintage}), and results under different ways of sharing grid land (\cref{fig:basis}).
\item \textbf{\cref{sec:app-nlcd}: Tracing Campuses from NLCD.} How we trace campus and gas plant outlines from land cover maps, and how they compare with IM3.
\item \textbf{\cref{sec:app-cases}: Case Studies, Carbon, and Water.} Plant records for the dedicated power contracts, and how we compare carbon, water, and land (RQ3; \cref{fig:endpoint,fig:cwl}).
\item \textbf{\cref{sec:app-mc}: Monte Carlo Ranges.} The ranges we draw inputs from in our uncertainty analysis (RQ1).
\item \textbf{\cref{sec:appendix}: Per-Datacenter Results.} Land per MW and land use impact ratios for all 42 datacenters (\cref{tab:all}).
\item \textbf{\cref{sec:app-grids}: Land Intensity of US Grids.} Grid land intensity and fuel-supply land intensity of 52 US grids, released as an open dataset (\cref{tab:grids}).
\end{itemize}

\section{Data and Parameters}
\label{sec:app-data}
\begin{figure}[t]
\centering
\includegraphics[width=\columnwidth]{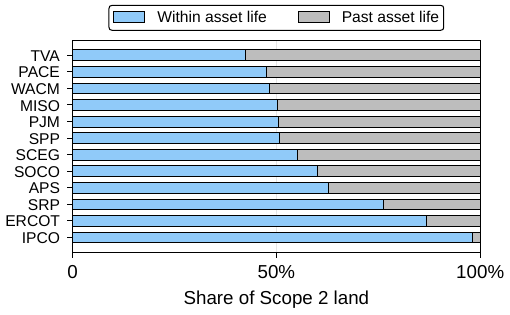}
\caption{Share of Scope~2 land at plants within and past their design life, in the 12 grids that serve our datacenters (EIA-860 operating years, 2025).}
\label{fig:vintage}
\end{figure}

\begin{figure}[t]
\centering
\includegraphics[width=\columnwidth]{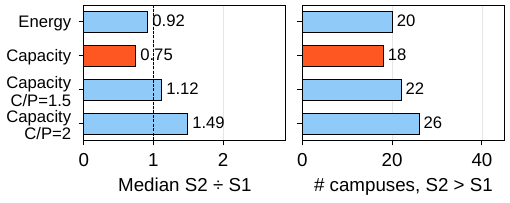}
\caption{Ratio of power-plant (Scope~2) to campus (Scope~1) land use impact for the 42 datacenters, under different ways of sharing grid land. The dashed line marks equality.}
\label{fig:basis}
\end{figure}

\cref{tab:data} lists all public data sources, \cref{tab:excluded} counts the datacenters we include and exclude, and \cref{tab:params} lists our default model parameters. \cref{fig:vintage} shows how much Scope~2 land in each of our 12 grids belongs to plants within and past their design life. \cref{fig:basis} compares the ratio of power-plant to campus land use impact under different ways of sharing grid land. We assign each datacenter to the grid that runs most of its ten nearest plants (\cref{sec:plantland}), with one exception: five of Meta Aiken's ten nearest plants belong to SOCO, but we assign it to SCEG, whose utility serves its site.

\textbf{Energy basis instead of capacity basis.} Sharing grid land under the energy basis instead of the capacity basis keeps the ranking of datacenters by total land use impact ($\rho = 0.99$) but changes the amounts (\cref{fig:basis}). Datacenter utilization ($u = 0.80$) exceeds grid load factors (0.49--0.72), so the capacity basis gives datacenters 10--38\% less power-plant land than the energy basis. Power-plant impact exceeds campus impact at 18 datacenters under the capacity basis, and at 20 under the energy basis.

\begin{table*}[t]
\centering
\small
\caption{Public datasets used in the evaluation. All sources are openly available.}
\label{tab:data}
\begin{tabular}{p{3.4cm}p{5.6cm}p{7.2cm}}
\toprule
Role & Dataset & Use \\
\midrule
Datacenters & Epoch AI Frontier Data Centers~\cite{epoch2026dc} & Current power (MW), power suppliers, construction timelines \\
Campus outlines & IM3 Open Source Data Center Atlas, v2026.11.02~\cite{im3atlas} & Campus and building polygons \\
Campus land cover & Annual NLCD Collection 1, v1.2~\cite{nlcd} & 30~m CONUS land cover for 2001, 2006, 2011, 2014, and 2017--2025 \\
Solar farms & USPVDB v4.0~\cite{uspvdb} & Array polygons of 6,611 US solar farms (site land and contracted farms) \\
Plant generation & EIA-923, 2025 final~\cite{eia923} & Annual net generation per plant and fuel; balancing authority \\
Plant location and age & EIA-860, 2025 final~\cite{eia860} & Plant coordinates; generator operating years \\
Grid demand & EIA-930, 2025~\cite{eia930} & Hourly demand per BA; system peak and load factor \\
Land use intensity & Lovering et al.~2022~\cite{lovering2022luie} & Median land per unit of generation by source (ha per TWh/yr), except solar and gas sites \\
Ecoregions & WWF Terrestrial Ecoregions 2001~\cite{olson2001teow} & Ecoregion of each campus and power plant \\
Land use impact factors & GLAM land use factors, v1.0.1~\cite{scherer2023glam,scherer2026glamdata} & Occupation and transformation factors, per ecoregion and land use type \\
Water scarcity factors & AWARE2.0, subnational~\cite{seitfudem2025aware2} & State-level factors for scarcity-weighted water consumption (RQ3) \\
Species loss factors & ReCiPe 2016, hierarchist~\cite{huijbregts2017recipe} & Species loss from carbon, water, and land (RQ3) \\
\bottomrule
\end{tabular}
\end{table*}

\begin{table}[t]
\centering
\small
\caption{Epoch AI US datacenters with current power above zero, by analysis set.}
\label{tab:excluded}
\setlength{\tabcolsep}{3pt}
\begin{tabular}{p{4.6cm}rr}
\toprule
Set & Datacenters & GW \\
\midrule
Main analysis & 42 & 9.4 \\
Excluded: no verifiable outline & 7 & 1.2 \\
Excluded: incomplete outline & 6 & 1.0 \\
Excluded: IM3 and NLCD outlines disagree & 4 & 1.4 \\
\bottomrule
\end{tabular}
\end{table}

\begin{table}[t]
\centering
\small
\caption{Summary of default model parameters.}
\label{tab:params}
\setlength{\tabcolsep}{3pt}
\begin{tabular}{p{4.2cm}p{3.6cm}}
\toprule
Parameter & Value \\
\midrule
Datacenter utilization $u$ & 0.80 (energy allocation only) \\
Charged power $P_c$ & $P$; scenarios $C/P = 1.5, 2$ \\
Campus design life $L$ & 20 years \\
Power plant lives $L$ & wind 25, solar and gas 30, coal 40, nuclear 60, hydro 80 years \\
GLAM land use proxy & campus and plants: Urban, Intense; solar: Urban, Light \\
Baseline year rule & +10 percentage points developed \\
Upstream fuel-supply share & gas 0.90, coal 0.55, nuclear 0.10 \\
Literature land per TWh/yr~\cite{lovering2022luie} & nuclear 7.1, wind 130, biomass 130, gas 410, hydro 650, coal 1,000~ha \\
Measured plant-site land & solar: per farm (USPVDB), else grid average ($\geq$10 farms), else 1,062~ha per TWh/yr; gas: 14~ha per TWh/yr \\
Missing generator age & plant-level share, else charged \\
Gas plants (case studies) & capacity factor 0.85; heat rate 9.0~MMBtu/MWh \\
\bottomrule
\end{tabular}
\end{table}

\section{Tracing Campuses from NLCD}
\label{sec:app-nlcd}
For 10 sites, IM3 outlines only the buildings, not the property. There, we group buildings that lie within 800~m of each other and 3~km of the site, keep the group with the most floor area, and take its convex hull plus a 50~m buffer. This hull approximates the fence line: at Stargate Abilene, for example, it covers 176~ha, whereas the NLCD outline covers 68~ha. To check IM3 and fill its gaps (\cref{sec:sample}), we trace each campus from Annual NLCD~\cite{nlcd}, the US government's yearly land cover map. NLCD divides the country into squares 30~m on a side, 0.09~ha each, and labels each square every year as developed, bare, crop, forest, and so on. We keep the squares that construction changed: those that were developed or bare in 2025 but not in an earlier map. As the earlier map, we take the latest of the 2001, 2006, 2011, 2014, and 2017 maps that is at least four years before the datacenter's first record in Epoch AI. The four-year gap keeps early site work from being counted as the land's previous use. We then mask nearby facilities and keep the largest group of pixels, of at least 2~ha, within 500~m of the campus location. To test these NLCD outlines, we compare them with the 30 IM3 outlines whose names match an Epoch AI datacenter one to one, so that IM3 surely outlines the right campus. For each campus, we measure how well the two outlines overlap as their shared area divided by their combined area, where 1 means identical. We report the median over the 30 campuses. The median overlap is 0.58, and the median NLCD outline is 0.79$\times$ the area of the IM3 outline, because NLCD labels lawns and ponds inside the fence as undeveloped. We trace the 60 new gas plants of \cref{sec:plantland} the same way.

\section{Case Studies, Carbon, and Water}
\label{sec:app-cases}
\subsection{Dedicated Supply}
\label{sec:dedicated}
Dedicated power contracts must be checked plant by plant. RQ3 (\cref{sec:cwl}) therefore studies three datacenters, each with a different kind of contract: Meta Huntsville (TVA), Meta Prometheus (PJM), and OpenAI Stargate Abilene (ERCOT).

\textbf{Contracted solar (Huntsville).} In 2018, TVA contracted two new solar farms for the datacenter under its Green Invest program: Muscle Shoals (227~MW in Colbert County, Alabama; EIA 62462) and Elora Solar (150~MW in Lincoln County, Tennessee; EIA 63719)~\cite{tfp2018tva}. We take their array polygons from USPVDB v4.0~\cite{uspvdb}, their 2025 net generation from EIA-923, and their pre-construction 2018 land cover from Annual NLCD.

\textbf{Gas serving only the datacenter (Prometheus).} Williams' Socrates North and South gas plants supply 400~MW directly to the Meta datacenter next to them, without a grid connection. Each occupies about 20~acres~\cite{williams2025socrates,opsb2025socrates}. We model them at a 0.85 capacity factor, typical of baseload gas units serving flat datacenter demand, which meets 90\% of the datacenter's electricity use.

\textbf{Grid plus on-site gas (Abilene).} The datacenter connects to ERCOT and holds a permit application for a 360.5~MW on-site simple-cycle gas plant~\cite{dcd2025abilene}. Because the turbines sit inside the campus fence, their direct site area is already counted in Scope~1. How much of the datacenter's demand they will meet is not public, so we test 0\%, 25\%, and 46\% (46\% corresponds to running the plant at a 0.85 capacity factor).

For dedicated gas units, Scope~2 site land uses reported plant acreage and Scope~3a fuel-supply land uses the upstream gas share from Lovering et al.\ (90\% of 410~ha per TWh/yr). Because siting filings do not disclose specific gas contracts, we place Scope~3a land in the nearest major producing basin: Appalachian mixed mesophytic forests for Ohio and Western short grasslands (Permian Basin) for Texas. New plants carry the full transformation harm.

\textbf{Operational carbon in case studies.} Grid carbon intensity is computed from 2025 EIA-923 fuel consumption and EPA emission factors: 0.307 (TVA), 0.337 (PJM), and 0.303 (ERCOT) t CO$_2$/MWh. On-site simple-cycle gas units use a heat rate of 9.0~MMBtu/MWh (typical of aeroderivative turbines and reciprocating engines), yielding 0.48~t CO$_2$/MWh.

\subsection{Carbon and Water}
\label{sec:setup-cwl}
In \cref{sec:cwl}, we share carbon and water by annual energy, because both grow with the electricity generated (MWh). Grid carbon intensity follows EIA-923 fuel use and EPA factors per grid. On-site cooling water uses the wet-bulb-modeled water usage effectiveness (WUE) of the nearest of 58 US cities~\cite{li2023thirsty,wu2025scarf} at a PUE of 1.2. Off-site electricity water uses technology water-consumption factors (WRI~2020) weighted by each BA's 2025 generation mix.

\begin{figure}[t]
\centering
\includegraphics[width=\columnwidth]{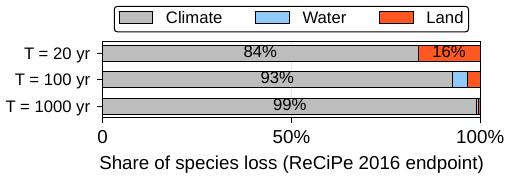}
\caption{Share of species loss from climate change, water consumption, and land use (Scopes~1, 2, and~3a) across the 42 datacenters, for each ReCiPe~2016 time horizon.}
\label{fig:endpoint}
\end{figure}

\begin{figure*}[t]
\centering
\includegraphics[width=\textwidth]{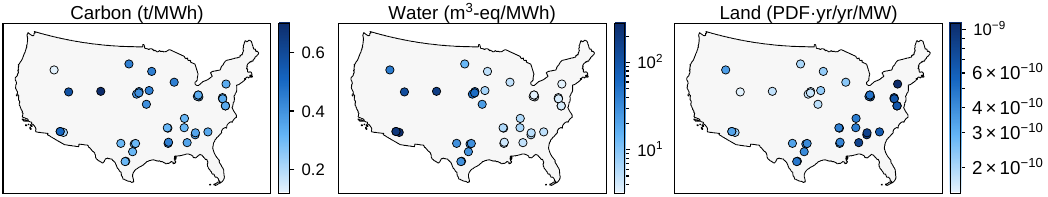}
\caption{Grid carbon intensity (t CO$_2$/MWh), AWARE scarcity-weighted water consumption (on-site plus off-site, m$^3$-eq/MWh), and \sysname{} land use impact per MW (GLAM, Scopes~1, 2, and~3a, at the median campus area per MW) across the 42 campus locations.}
\label{fig:cwl}
\end{figure*}

To compare them as species loss, we convert climate change and water consumption to species$\cdot$yr with the default (hierarchist) factors of ReCiPe~2016 as in BIRDS ($2.80\times10^{-9}$ species$\cdot$yr/kg CO$_2$ and $1.35\times10^{-8}$ species$\cdot$yr/m$^3$ at the 100-year horizon)~\cite{huijbregts2017recipe,shi2026birds}. For unit consistency in \cref{fig:endpoint}, Scope~1, 2, and~3a land areas are converted using ReCiPe's artificial-land factors (occupation 0.73 and relaxation 12.4 annual-crop equivalents, at $8.88\times10^{-9}$ species/m$^2$-eq)~\cite{huijbregts2017recipe}, with transformation amortized via \cref{eq:impact}. Without converting to species loss (\cref{fig:cwl}), water is weighted by state-level AWARE~2.0 non-agricultural scarcity factors~\cite{seitfudem2025aware2}, and land is evaluated with GLAM as in the main text.

\section{Monte Carlo Ranges}
\label{sec:app-mc}
Each of the 2,000 Monte Carlo draws in \cref{sec:validation} samples: (1) Scope~2 site land intensity per technology (log-uniform: 0.8--1.9$\times$ for solar, spanning hold-out error to the literature median; 0.31--2.67$\times$ for gas, our measured IQR; and 0.5--2.0$\times$ for other sources); (2) Scope~3a fuel-supply intensity (0.5--2.0$\times$); (3) asset lifetimes $L$ (0.75--1.5$\times$), charging transformation only for capacity younger than the drawn $L$; (4) solar GLAM proxy (\emph{Urban, Light} vs.\ \emph{Urban, Intense}); (5) grid load factors ($\pm$10\%); (6) campus areas (0.8--1.25$\times$); and (7) campus lifetime (15--30 years). Technology intensities are shared across datacenters within a draw, whereas load factors and campus areas vary independently per site.

\section{Per-Datacenter Results}
\label{sec:appendix}

\cref{tab:all} reports key metrics for all 42 datacenters in our main analysis, ordered from the lowest to the highest campus area per MW $d$ (dense to spread out). Our data release includes the IM3 outline matched to each campus, the source of each outline, and the reason each excluded datacenter was left out.

\begin{table*}[t]
\centering
\small
\caption{Main-analysis AI datacenters ordered by campus land intensity $d$ (ha/MW). $\lambda$: grid Scope~2 land intensity per MW of grid peak (ha/MW). L2: Scope~2 $\div$ Scope~1 area ratio; B2: Scope~2 $\div$ Scope~1 land use impact ratio; B23: combined Scopes~2+3a $\div$ Scope~1 land use impact ratio (capacity allocation with $P_c = P$).}
\label{tab:all}
\setlength{\tabcolsep}{6pt}
\renewcommand{\arraystretch}{0.92}
\begin{tabular}{llrrrrrrr}
\toprule
Datacenter & Grid & MW & ha & $d$ & $\lambda$ & L2 & B2 & B23 \\
\midrule
Colossus 2 & TVA & 1,246 & 50 & 0.04 & 0.87 & 21.5 & 6.89 & 26.7 \\
Fairwater Atlanta & SOCO & 636 & 50 & 0.08 & 0.79 & 10.0 & 3.54 & 14.0 \\
Google Lancaster & PJM & 137 & 14 & 0.10 & 0.68 & 6.5 & 4.72 & 24.6 \\
Google Midlothian & ERCO & 103 & 16 & 0.16 & 1.44 & 9.2 & 2.94 & 6.7 \\
Google Bristow & PJM & 238 & 38 & 0.16 & 0.68 & 4.3 & 0.95 & 4.9 \\
Google Arcola & PJM & 77 & 15 & 0.19 & 0.68 & 3.5 & 0.78 & 4.1 \\
Stargate Abilene & ERCO & 824 & 176 & 0.21 & 1.44 & 6.7 & 5.48 & 12.5 \\
QTS Richmond 1 & PJM & 238 & 54 & 0.23 & 0.68 & 3.0 & 0.67 & 3.5 \\
QTS Richmond 2 & PJM & 180 & 41 & 0.23 & 0.68 & 3.0 & 0.66 & 3.5 \\
AWS Berwick & PJM & 108 & 28 & 0.26 & 0.68 & 2.6 & 0.22 & 1.1 \\
Colossus 1 & TVA & 340 & 89 & 0.26 & 0.87 & 3.3 & 1.17 & 4.5 \\
STACK NVA02 & PJM & 85 & 26 & 0.30 & 0.68 & 2.2 & 0.50 & 2.6 \\
Microsoft SAT14 & ERCO & 47 & 15 & 0.31 & 1.44 & 4.6 & 1.47 & 3.3 \\
QTS Richmond 3 & PJM & 144 & 45 & 0.32 & 0.68 & 2.1 & 0.48 & 2.5 \\
Microsoft Osmium & MISO & 190 & 66 & 0.35 & 1.26 & 3.6 & 1.75 & 6.3 \\
Google Columbus & PJM & 303 & 107 & 0.35 & 0.68 & 1.9 & 1.41 & 7.3 \\
Google Mesa & SRP & 183 & 66 & 0.36 & 0.36 & 1.0 & 0.41 & 1.7 \\
Fairwater Wisconsin & MISO & 369 & 133 & 0.36 & 1.26 & 3.5 & 1.27 & 4.6 \\
CoreWeave Ellendale & MISO & 68 & 25 & 0.37 & 1.26 & 3.4 & 4.37 & 15.7 \\
Meta Prometheus & PJM & 471 & 197 & 0.42 & 0.68 & 1.6 & 1.18 & 6.2 \\
Google Papillion & SPP & 237 & 106 & 0.45 & 1.12 & 2.5 & 1.33 & 3.4 \\
Google New Albany & PJM & 333 & 162 & 0.49 & 0.68 & 1.4 & 1.02 & 5.3 \\
Meta Aiken & SCEG & 129 & 67 & 0.52 & 1.03 & 2.0 & 0.50 & 1.4 \\
Microsoft Goodyear & AZPS & 202 & 107 & 0.53 & 2.24 & 4.2 & 1.68 & 2.2 \\
Meta Rosemount & MISO & 178 & 96 & 0.54 & 1.26 & 2.3 & 1.12 & 4.0 \\
Amazon Ridgeland & MISO & 228 & 124 & 0.54 & 1.26 & 2.3 & 0.18 & 0.7 \\
Amazon Madison & MISO & 284 & 154 & 0.54 & 1.26 & 2.3 & 0.18 & 0.7 \\
Meta Temple & ERCO & 178 & 128 & 0.72 & 1.44 & 2.0 & 0.63 & 1.4 \\
Stream Phoenix & AZPS & 64 & 47 & 0.74 & 2.24 & 3.0 & 1.21 & 1.6 \\
Google Omaha & SPP & 237 & 182 & 0.77 & 1.12 & 1.5 & 0.77 & 2.0 \\
xAI QTS Atlanta & SOCO & 17 & 14 & 0.79 & 0.79 & 1.0 & 0.36 & 1.4 \\
Microsoft SAT40 & ERCO & 75 & 67 & 0.90 & 1.44 & 1.6 & 0.33 & 0.8 \\
Meta Kuna & IPCO & 152 & 148 & 0.97 & 2.41 & 2.5 & 3.67 & 4.0 \\
Meta Cheyenne & WACM & 152 & 151 & 0.99 & 2.38 & 2.4 & 0.72 & 1.4 \\
Google Kansas City & SPP & 105 & 114 & 1.09 & 1.12 & 1.0 & 0.42 & 1.1 \\
Meta Montgomery & SOCO & 153 & 188 & 1.23 & 0.79 & 0.6 & 0.23 & 0.9 \\
Google Red Oak & ERCO & 77 & 115 & 1.49 & 1.44 & 1.0 & 0.31 & 0.7 \\
Meta Huntsville & TVA & 146 & 223 & 1.53 & 0.87 & 0.6 & 0.18 & 0.7 \\
Meta Eagle Mountain & PACE & 133 & 211 & 1.59 & 1.97 & 1.2 & 0.47 & 0.9 \\
Meta Gallatin & TVA & 87 & 158 & 1.82 & 0.87 & 0.5 & 0.15 & 0.6 \\
Google Lincoln & SPP & 141 & 258 & 1.83 & 1.12 & 0.6 & 0.32 & 0.8 \\
Meta Sarpy & SPP & 80 & 186 & 2.32 & 1.12 & 0.5 & 0.26 & 0.7 \\
\bottomrule
\end{tabular}
\end{table*}

\section{Land Intensity of US Grids}
\label{sec:app-grids}
We apply the method of \cref{sec:plantland} to the 52 US grids that report at least 8,000 hours of demand in EIA Form~930 for 2025~\cite{eia930} and have power plants with positive net generation in EIA Form~923 (one grid, HST, reports demand but no positive generation), using the same plant data, land inputs, and peak definition as for the 12 grids in our main analysis. For those 12 grids, the results are identical to the main analysis. \cref{tab:grids} lists the load factor, grid land intensity $\lambda$, and fuel-supply land intensity $\lambda_{3a}$ of each grid. Among the 45 grids that generate between half and twice their own demand, which together serve 99\% of the demand in these 52 grids, $\lambda$ varies 18.5$\times$, from 0.23~ha/MW (GVL) to 4.20~ha/MW (GCPD). We release these values, with the land use impact per MW of peak of each grid, as an open dataset.

\begin{table*}[t]
\centering
\small
\caption{Load factor (LF), grid land intensity $\lambda$ (Scope~2 ha per MW of peak), and fuel-supply land intensity $\lambda_{3a}$ (Scope~3a ha per MW of peak) of 52 US grids in 2025, sorted by $\lambda$. $^\dagger$: grids that generate less than half or more than twice their own demand, whose land mostly serves exports or whose demand is mostly met by imports.}
\label{tab:grids}
\setlength{\tabcolsep}{4pt}
\begin{tabular}{lrrr|lrrr|lrrr}
\toprule
Grid & LF & $\lambda$ & $\lambda_{3a}$ & Grid & LF & $\lambda$ & $\lambda_{3a}$ & Grid & LF & $\lambda$ & $\lambda_{3a}$ \\
\midrule
GVL & 0.52 & 0.23 & 1.27 & NYIS & 0.57 & 0.89 & 0.92 & PACE & 0.65 & 1.97 & 1.90 \\
TAL & 0.56 & 0.28 & 1.73 & AECI & 0.47 & 1.01 & 1.75 & IID & 0.39 & 2.04 & 0.59 \\
SEC$^\dagger$ & 0.28 & 0.29 & 1.00 & SCEG & 0.58 & 1.03 & 1.27 & SPA$^\dagger$ & 0.45 & 2.09 & 0.43 \\
SRP & 0.49 & 0.36 & 0.81 & TEC & 0.58 & 1.06 & 1.47 & AZPS & 0.54 & 2.24 & 1.49 \\
JEA & 0.55 & 0.40 & 1.87 & SPP & 0.64 & 1.12 & 1.36 & CISO & 0.61 & 2.28 & 0.62 \\
DUK & 0.58 & 0.43 & 0.91 & PSCO & 0.59 & 1.24 & 1.06 & WACM & 0.72 & 2.38 & 2.42 \\
TIDC & 0.51 & 0.48 & 1.41 & MISO & 0.64 & 1.26 & 1.66 & IPCO & 0.56 & 2.41 & 0.45 \\
ISNE & 0.54 & 0.51 & 1.00 & BANC & 0.48 & 1.41 & 0.80 & NWMT & 0.69 & 2.56 & 2.06 \\
PSEI$^\dagger$ & 0.62 & 0.58 & 1.29 & TEPC & 0.50 & 1.41 & 1.72 & CHPD$^\dagger$ & 0.46 & 2.65 & 0.00 \\
FPL & 0.59 & 0.63 & 1.23 & NEVP & 0.52 & 1.44 & 1.21 & BPAT & 0.66 & 2.70 & 0.35 \\
PJM & 0.61 & 0.68 & 1.36 & ERCO & 0.68 & 1.44 & 1.38 & DOPD & 0.58 & 3.34 & 0.00 \\
FMPP & 0.57 & 0.68 & 1.98 & LDWP & 0.54 & 1.47 & 1.47 & WAUW$^\dagger$ & 0.59 & 3.35 & 0.00 \\
PGE & 0.62 & 0.70 & 1.51 & PNM & 0.62 & 1.80 & 0.42 & TPWR & 0.59 & 3.36 & 0.00 \\
EPE & 0.47 & 0.76 & 1.26 & SC & 0.61 & 1.82 & 2.44 & SCL & 0.64 & 3.63 & 0.00 \\
CPLE & 0.54 & 0.76 & 0.84 & AVA & 0.63 & 1.92 & 0.64 & GCPD & 0.74 & 4.20 & 0.00 \\
SOCO & 0.60 & 0.79 & 1.43 & PACW$^\dagger$ & 0.61 & 1.93 & 0.71 & CPLW$^\dagger$ & 0.47 & 4.26 & 0.00 \\
FPC & 0.54 & 0.80 & 1.60 & LGEE & 0.60 & 1.94 & 2.69 & & & & \\
TVA & 0.60 & 0.87 & 1.18 & WALC & 0.53 & 1.97 & 0.61 & & & & \\
\bottomrule
\end{tabular}
\end{table*}

\end{document}